%% file: main.tex
\documentclass[a4paper,11pt]{article}

\usepackage{jheppub}
\usepackage{physics}
\usepackage{graphicx}
\usepackage{subfigure}
\usepackage{makecell}
\usepackage{indentfirst} 

\newcommand{\Lc}{\Lambda_c^{+}}
\newcommand{\ALc}{\bar{\Lambda}_c^{-}}
\newcommand{\Lcpair}{\Lambda_c^{+}\bar{\Lambda}_c^{-}}
\newcommand{\Lcppipipi}{\Lambda_c^{+}\to p\pi^-\pi^+\pi^0}
\newcommand{\Lcpkpipi}{\Lambda_c^{+}\to p K^-\pi^+\pi^0}
\newcommand{\eeLcpair}{e^+e^-\rightarrow\Lambda_c^{+}\bar{\Lambda}_c^{-}}
\newcommand{\pigg}{\pi^0\to\gamma\gamma}
\newcommand{\BESIIIorcid}[1]{\href{https://orcid.org/#1}{\hspace*{0.1em}\raisebox{-0.45ex}{\includegraphics[width=1em]{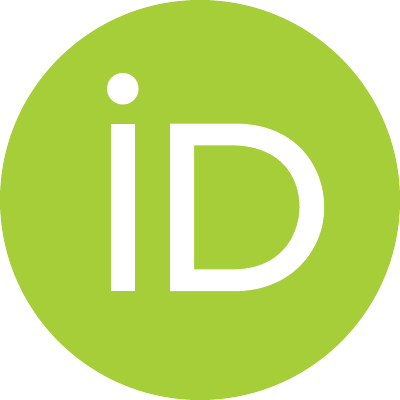}}}}

\title{\boldmath Observation of $\Lcppipipi$}
\collaboration{The BESIII collaboration\\ \includegraphics[height=17mm]{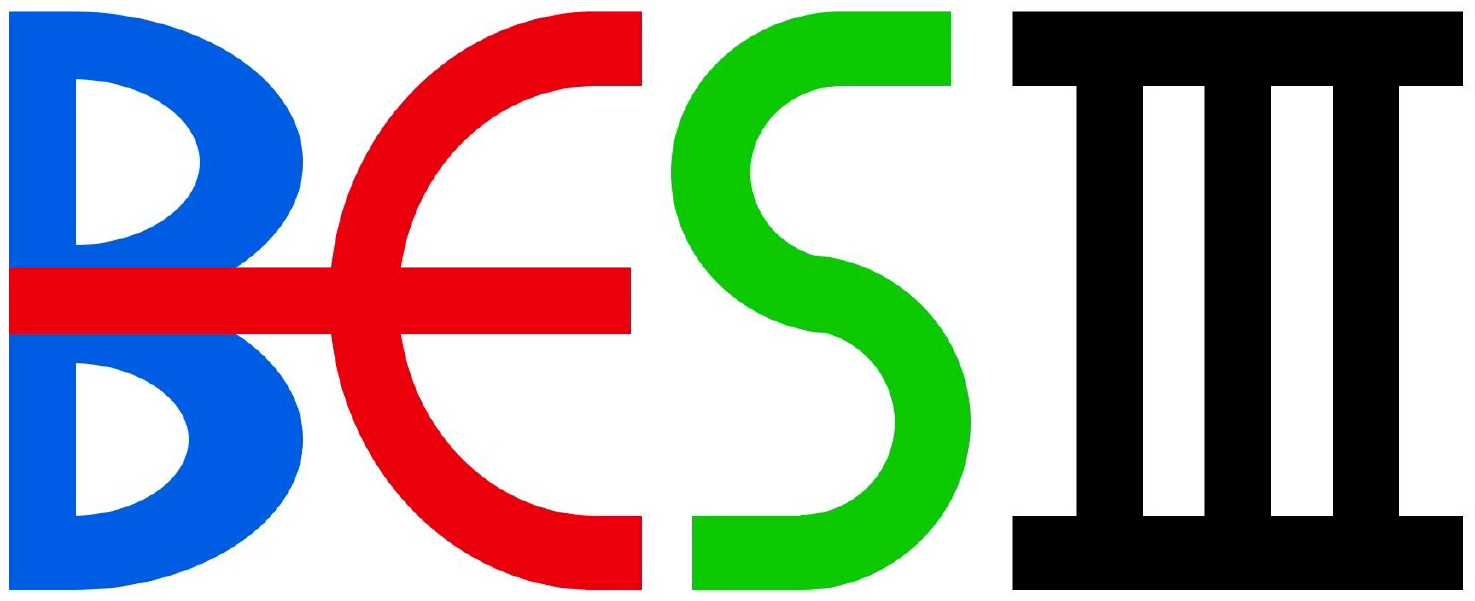}}
\emailAdd{besiii-publications@ihep.ac.cn}

\abstract{
Using $e^+e^-$ collision data corresponding to an integrated luminosity of $4.5~\mathrm{fb}^{-1}$ collected with the BESIII detector at center-of-mass energies between $4.5995~\mathrm{GeV}$ and $4.6988~\mathrm{GeV}$, we report the first observation of the Cabibbo-suppressed decay $\Lambda_c^{+}\to p\pi^-\pi^+\pi^0$. A transformer-based deep learning framework is developed to effectively separate the signal process from the $\Lambda_c^+ \bar{\Lambda}_c^-$ and non-$\Lambda_c^+ \bar{\Lambda}_c^-$ hadronic backgrounds. Comprehensive validation and systematic uncertainty studies are performed to ensure the robustness of the measurement. The relative branching fraction with respect to the reference channel $\Lambda_c^{+}\to p K^-\pi^+\pi^0$ is obtained as: 
\[
\frac{\mathcal{B}(\Lambda_c^{+}\to p\pi^-\pi^+\pi^0)}{\mathcal{B}(\Lambda_c^{+}\to p K^-\pi^+\pi^0)} = 0.156 \pm 0.011_{\mathrm{stat}} \pm 0.015_{\mathrm{syst}}.
\]
Based on the known $\mathcal{B}(\Lambda_c^{+}\to p K^-\pi^+\pi^0)$, the branching fraction is obtained to be 
\[
\mathcal{B}(\Lambda_c^{+}\to p\pi^-\pi^+\pi^0) = (7.64 \pm 0.54_{\mathrm{stat}} \pm 0.71_{\mathrm{syst}} \pm 0.23_{\mathrm{ref}}) \times 10^{-3}.
\]
 This result provides a new constraint on Cabibbo-suppressed decay dynamics and new inputs for tests of isospin symmetry, while revealing a significant deviation from theoretical predictions.
}

\begin{document}
\maketitle
\flushbottom


\section{Introduction}
\label{sec:intro}
The complex interplay between the strong and weak interactions manifests itself in the weak decays of charmed baryons~\cite{intro:cheng2022charmed}. Their decay amplitudes generally receive contributions from both factorizable and non-factorizable components~\cite{intro:chau1983quark}. While non-factorizable effects are usually negligible in charmed meson decays~\cite{intro:chau1986quark}, they play a significant role in charmed baryon decays~\cite{intro:chau1996analysis} such as the $\Lc$ baryon. Progress in understanding $\Lc$ decays has been slow over the past decade due to limited data samples, particularly for Cabibbo-suppressed decays with small branching fractions (BFs)~\cite{intro:li2026experimental}. As a result, several puzzles remain unresolved. These include the observation that SU(3) flavour symmetry breaking due to the mass hierarchy $m_s \gg m_{u,d}$ is significant in $\Xi_c^0$ decays~\cite{intro:geng20183} but much smaller in $\Lc$ decays~\cite{intro:ParticleDataGroup:2026mpi, intro:ablikim2022measurement}, as well as the discrepancy between theoretical predictions and experimental measurements for $\Lc \to p\pi^0$ decay~\cite{DNN:PhysRevD.111.L051101}. Therefore, a detailed investigation of $\Lc$ decays, accounting for the contributions of non-factorizable amplitudes and their interference with factorizable components, is essential. 

\begin{figure}[htbp]
\centering
\subfigure{\includegraphics[width=0.32\textwidth]{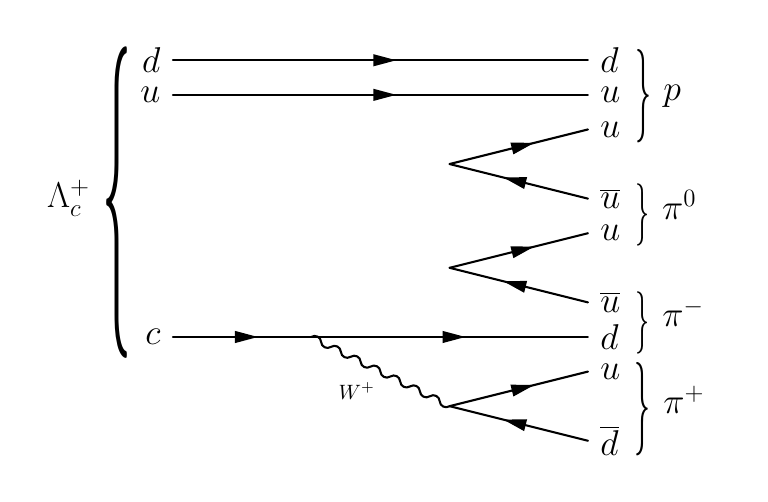}}
\subfigure{\includegraphics[width=0.32\textwidth]{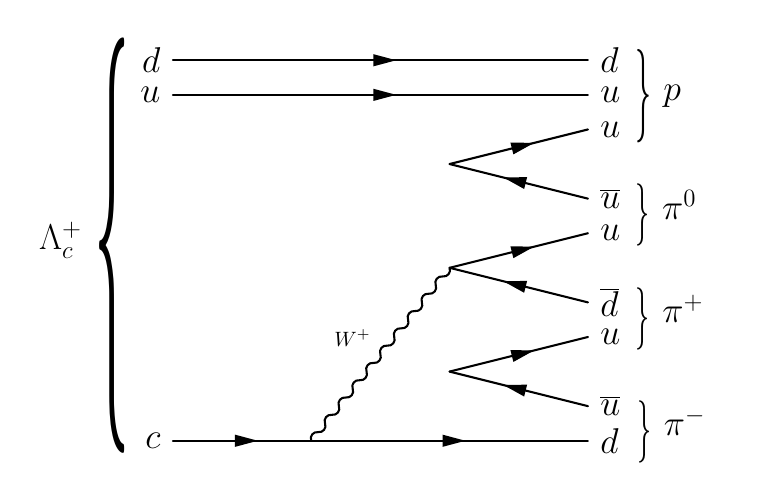}}
\subfigure{\includegraphics[width=0.32\textwidth]{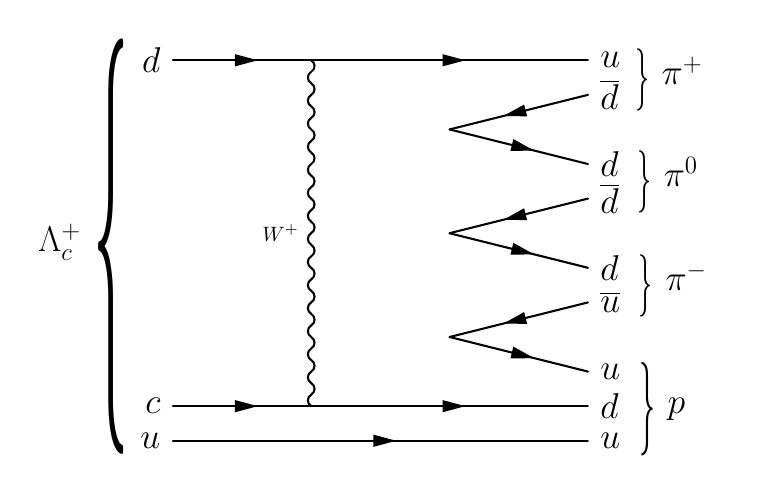}}
\caption{The diagrams of the (left) external W-emission, (center) internal W-emission and (right) W-exchange processes for $\Lcppipipi$.}
\label{fig:Feynman_diagram}
\end{figure}

The decay $\Lcppipipi$ provides an ideal channel for such an analysis. Fig.~\ref{fig:Feynman_diagram} shows some representative topological diagrams for this singly Cabibbo-suppressed four-body decay, which receives contributions from both external and internal $W$-emission diagrams and the non-factorizable $W$-exchange diagram. Based on the statistical isospin model, the predicted BF is $(3.04 \pm 0.76) \times 10^{-3}$~\cite{intro:gronau2018overview, intro:gronau2018addendum}, obtained as the geometric mean of the BFs for $\Lambda_c^+\rightarrow p\pi^+\pi^-$ and $\Lambda_c^+\rightarrow p\pi^+\pi^+\pi^-\pi^-$. However, resonant substructures in four-body decays can lead to deviations from the statistical isospin expectation. The BF of $\Lcppipipi$ has not yet been measured, and a determination of this decay rate will provide a sensitive probe of non-factorizable dynamics and potential SU(3) flavour-symmetry breaking effects in charmed baryon decays.

In this work, we report the first observation of the decay $\Lcppipipi$, based on $e^+e^-$ collision data corresponding to an integrated luminosity of $4.5~\mathrm{fb}^{-1}$ collected with the \mbox{BESIII} detector at seven center-of-mass energies between $4.5995~\mathrm{GeV}$ and $4.6988~\mathrm{GeV}$~\cite{intro:Ablikim_2022_1,intro:Ablikim_2022_2}. The BF reported in this work excludes contributions from the decays $\Lc\to p\omega$, $p\eta$, and $p\phi$, followed by $\omega,\eta, \phi\to\pi^+\pi^-\pi^0$. The signal process $\Lcppipipi$ is reconstructed using the single-tag (ST) method~\cite{intro:Li2021iwf}. A deep neural network (DNN) is trained on Monte Carlo (MC) simulated event samples to perform a ternary classification, distinguishing the signal from the $\Lcpair$ backgrounds and hadronic background. Several deep learning techniques are applied simultaneously to enhance results. In addition to the signal channel $\Lcppipipi$, the reference channel $\Lcpkpipi$ is analysed, and their relative BF is measured to mitigate several systematic uncertainties, particularly those associated with the DNN model.


\section{BESIII detector and MC simulation}
\label{sec:dec}
The BESIII detector~\cite{det:ABLIKIM2010345} records symmetric $e^+e^-$ collisions provided by BEPCII storage ring~\cite{Yu:2026zix}, in the center-of-mass energy range from 1.84 to 4.95~GeV, with a peak luminosity of $1.1\times 10^{33} ~\mathrm{cm^{-2}s^{-1}}$ achieved at $\sqrt{s} = 3.773~\mathrm{GeV}$. Large data samples have been collected in this energy region~\cite{det:Ablikim_2020}. The cylindrical core of the BESIII detector covers $93\%$ of the full solid angle and consists of a helium-based multilayer drift chamber~(MDC), a time-of-flight system~(TOF), and a CsI(Tl) electromagnetic calorimeter~(EMC), which are all enclosed in a superconducting solenoidal magnet providing a 1.0~T magnetic field. The solenoid is supported by an octagonal flux-return yoke with resistive plate counter muon identification modules interleaved with steel. The charged-particle momentum resolution at $1~\mathrm{GeV}/c$ is $0.5\%$, and the resolution of the specific energy loss $\mathrm{d}E/\mathrm{d}x$ in the MDC is $6\%$ for electrons from Bhabha scattering. The EMC measures photon energies with a resolution of $2.5\%(5\%)$ at $1~\mathrm{GeV}$ in the barrel (end-cap) region. The time resolution in the plastic scintillator TOF barrel region is 68~ps, while that in the end cap region was 110~ps. The end-cap TOF system was upgraded in 2015 using multigap resistive plate chamber technology, providing a time resolution of 60~ps, which benefits $87\%$ of the data used in this analysis~\cite{det:li2017study, det:guo2017study, det:cao2020design}.

MC-simulated data samples produced with a {\sc geant4}-based~\cite{det:collaboration2003geant4} software package, which includes the geometric and material description of the BESIII detector and the detector response~\cite{det:zheng2008method, det:liang2009uniform}, are used to determine detection efficiencies, to estimate backgrounds, and to train the DNN. The simulation models the beam
energy spread and initial state radiation (ISR) in the $e^+e^-$ annihilations with the generator {\sc kkmc}~\cite{det:jadach2001coherent, det:jadach2000precision}. The inclusive MC sample includes the production of open charm processes, ISR production of vector charmonium(-like) states, and the continuum processes incorporated in {\sc kkmc}. All particle decays are modelled with {\sc evtgen}~\cite{det:lange2001evtgen, det:rong2008event}~using BFs either taken from the Particle Data Group (PDG)~\cite{intro:ParticleDataGroup:2026mpi}, when available, or otherwise estimated with {\sc lundcharm}~\cite{det:chen2000event, det:yang2014tuning}. Final state radiation from charged final state particles is incorporated using the {\sc photos} package~\cite{det:barberio1991photos}. Several dominant $\Lc$ decays are generated with the partial wave analysis (PWA) based model. For signal MC samples, the signal channel $\Lcppipipi$ is generated with the phase space model. In contrast, the reference channel $\Lcpkpipi$ is generated with an approximate, unpublished version of a PWA-based model from a previous $\Lcpkpipi$ BF analysis~\cite{sum:liuying} which incorporates contributions from several resonances among the final-state particles in order to obtain proper efficiency. The $\pi^0$ meson is forced to decay exclusively into two photons in the simulation of both channels, and the $\ALc$ decays inclusively in both channels. In total, seven million events are produced for each channel, with one million events at each energy point.
The inclusion of charge-conjugate modes is implied throughout this paper, assuming negligible $CP$ violation.


\section{Analysis methodology}
\label{sec:method}
At center-of-mass energies between $4.5995~\mathrm{GeV}$ and $4.6988~\mathrm{GeV}$, the $\Lc$ baryon is produced in pairs through the process $\eeLcpair$. In this study, either the $\Lc$ or $\ALc$ baryon is reconstructed, while the other baryon is left unconstrained. The $\pi^0$ meson candidates are reconstructed from the $\pigg$ decay. 
Following the standard $\Lc$ selection, a transformer-based model is trained by using signal MC samples, $\Lcpair$ background MC samples, and hadronic background MC samples to perform ternary classification on data. The classifier output is subsequently used to suppress background contamination by applying a veto on low-probability events.

In addition to the signal channel $\Lcppipipi$, the decay $\Lcpkpipi$, which has a similar final-state topology, is selected as a reference channel to validate the analysis strategy and constrain systematic uncertainties. To combine results across different energy points, the relative BF is determined as
\begin{equation}
\label{eq:rbf}
\frac{\mathcal{B}\!\left(\Lcppipipi\right)}{\mathcal{B}\!\left(\Lcpkpipi\right)} =
\frac{\sum_i \left(N_{\rm sig}^i / \epsilon_{\rm sig}^i\right)_{\Lcppipipi}}
     {\sum_i \left(N_{\rm sig}^i / \epsilon_{\rm sig}^i\right)_{\Lcpkpipi}},
\end{equation}
where the index $i$ denotes the data sample at the $i^{th}$ center-of-mass energy point, $N_{\rm sig}^i$ is the signal yield, and $\epsilon_{\rm sig}^i$ is the corresponding detection efficiency.


\section{Single-tag analysis}
\label{sec:ST}
Candidates for $\Lcppipipi$ and $\Lcpkpipi$ are reconstructed from combinations of proton, pion, kaon, and photon candidates that satisfy the following selection criteria.

Charged tracks are reconstructed in the MDC. The polar angle $\theta$ of each track with respect to the MDC symmetry axis must satisfy $|\cos\theta| < 0.93$. The distance of closest approach to the interaction point is required to be less than $1~\mathrm{cm}$ in the transverse plane and less than $10~\mathrm{cm}$ along the beam direction. Particle identification (PID) is performed using combined information from the specific ionization energy loss ($dE/dx$) in the MDC and the TOF measurements. For each hadron hypothesis, $h$ ($h = p, K, \pi$), a likelihood $\mathcal{L}(h)$ is calculated.  
Protons are identified by requiring $\mathcal{L}(p) > \mathcal{L}(K)$, $\mathcal{L}(p) > \mathcal{L}(\pi)$, and $\mathcal{L}(p) > 0.001$.  
Pions are identified by requiring $\mathcal{L}(\pi) > \mathcal{L}(K)$ and $\mathcal{L}(\pi) > 0$.  
Kaons are identified by requiring $\mathcal{L}(K) > \mathcal{L}(\pi)$ and $\mathcal{L}(K) > 0$.  

Electromagnetic shower candidates are reconstructed in the EMC. The deposited energy of each shower must exceed $25~\mathrm{MeV}$ in the barrel region ($|\cos\theta|<0.8$) and $50~\mathrm{MeV}$ in the end cap regions ($0.86<|\cos\theta|<0.92$). To suppress electronic noise unrelated to the event, the difference between the EMC time and the event start time is required to be within $700~\mathrm{ns}$~\cite{ST:guan2014study}. To reject showers associated with charged tracks, the angle between the shower and the nearest charged track must be greater than $10^{\circ}$, and greater than $20^{\circ}$ if the closest track is an anti-proton. Showers satisfying these criteria are considered as photon candidates.

Neutral pions are reconstructed from pairs of photon candidates whose invariant mass lies within $(0.115,\,0.150)~\mathrm{GeV}/c^2$. A kinematic fit constrains the invariant mass of the photon pair to the nominal $\pi^0$ mass~\cite{intro:ParticleDataGroup:2026mpi}. The $\chi^2$ of the fit is required to be less than 25. Combinations in which both photons are detected in the end cap regions are rejected due to poorer energy resolution.

For the reconstruction of the signal channel $\Lcppipipi$, at least one proton candidate, two oppositely charged pion candidates, and one $\pi^0$ meson candidate are required. Signal candidates are selected using the energy difference, $\Delta E$, and the beam-constrained mass, $M_{\rm BC}$, defined as
\begin{align}
\Delta E &= E_{\Lc} - E_{\rm beam}, \\
M_{\rm BC} &= \sqrt{E_{\rm beam}^2/c^4 - |\vec{p}_{\Lc}|^2/c^2},
\end{align}
where $E_{\rm beam}$ is the beam energy, and $\vec{p}_{\Lc}$ and $E_{\Lc}$ are the momentum and energy of the $\Lc$ candidate in the $e^+e^-$ rest frame, respectively.  
Candidates are required to satisfy $\Delta E \in (-0.04,\,0.03)~\mathrm{GeV}$ and $M_{\rm BC} > 2.25~\mathrm{GeV}/c^2$.  

To suppress backgrounds from specific decays, the invariant masses $M_{p\pi^-}$, $M_{p\pi^0}$, and $M_{\pi^+\pi^-}$ are required to be outside the ranges $(1.10,\,1.12)~\mathrm{GeV}/c^2$, $(1.17,\,1.20)~\allowbreak\mathrm{GeV}/c^2$, and $(0.47,\,0.51)~\mathrm{GeV}/c^2$, respectively. These vetoes remove contributions from $\Lc\to\pi^+\pi^0\Lambda$, $\Lc\to\pi^+\pi^-\Sigma^+$, and $\Lc\to p\pi^0K_S^0$ backgrounds. The invariant mass $M_{\pi^+\pi^-\pi^0}$ is further required to be greater than $0.85~\mathrm{GeV}/c^2$ to suppress $\Lc\to p\eta$ and $\Lc\to p\omega$ backgrounds. The decay $\Lc\to p\phi$ is also not considered as a signal component, but no dedicated veto is applied for $p\phi$ due to its negligible contribution. However, $\Lc\to\Delta^{++}\rho^-$, $\Lc\to\Delta^{+}\rho^0$ and $\Lc\to\Delta^{0}\rho^+$ are treated as part of the signal component due to the broad width of the $\Delta$ resonance, which complicates separation from non-resonant signal. In events with multiple $\Lc$ candidates, the one with the smallest $|\Delta E|$ is retained.

For the reference channel $\Lcpkpipi$, at least one proton candidate, one $K^-$ candidate, one $\pi^+$ candidate, and one $\pi^0$ meson candidate are required. The energy difference $\Delta E$ and beam-constrained mass $M_{\rm BC}$ must satisfy $\Delta E \in (-0.060,\,0.041)~\mathrm{GeV}$, and $M_{\rm BC} > 2.25~\mathrm{GeV}/c^2$. 

\begin{figure}[htbp]
\centering
\subfigure{\includegraphics[width=0.45\textwidth]{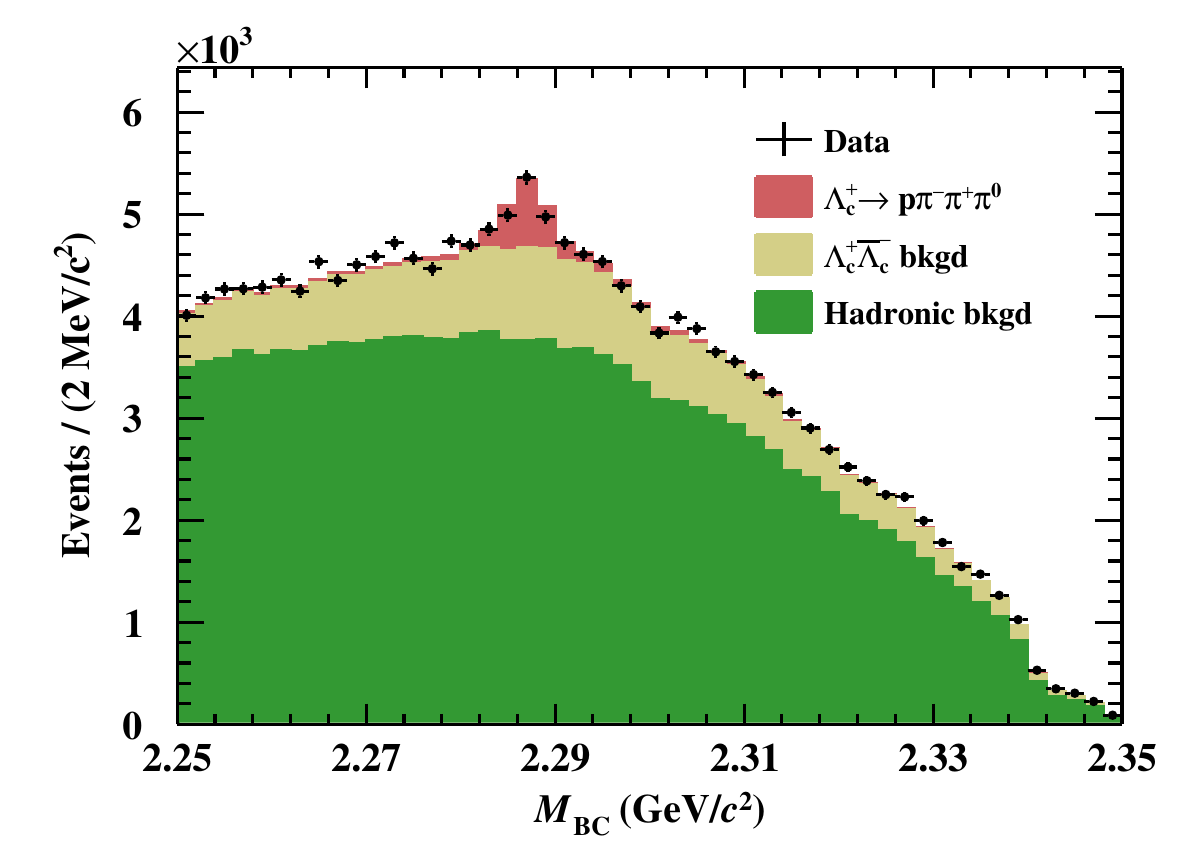}}
\subfigure{\includegraphics[width=0.45\textwidth]{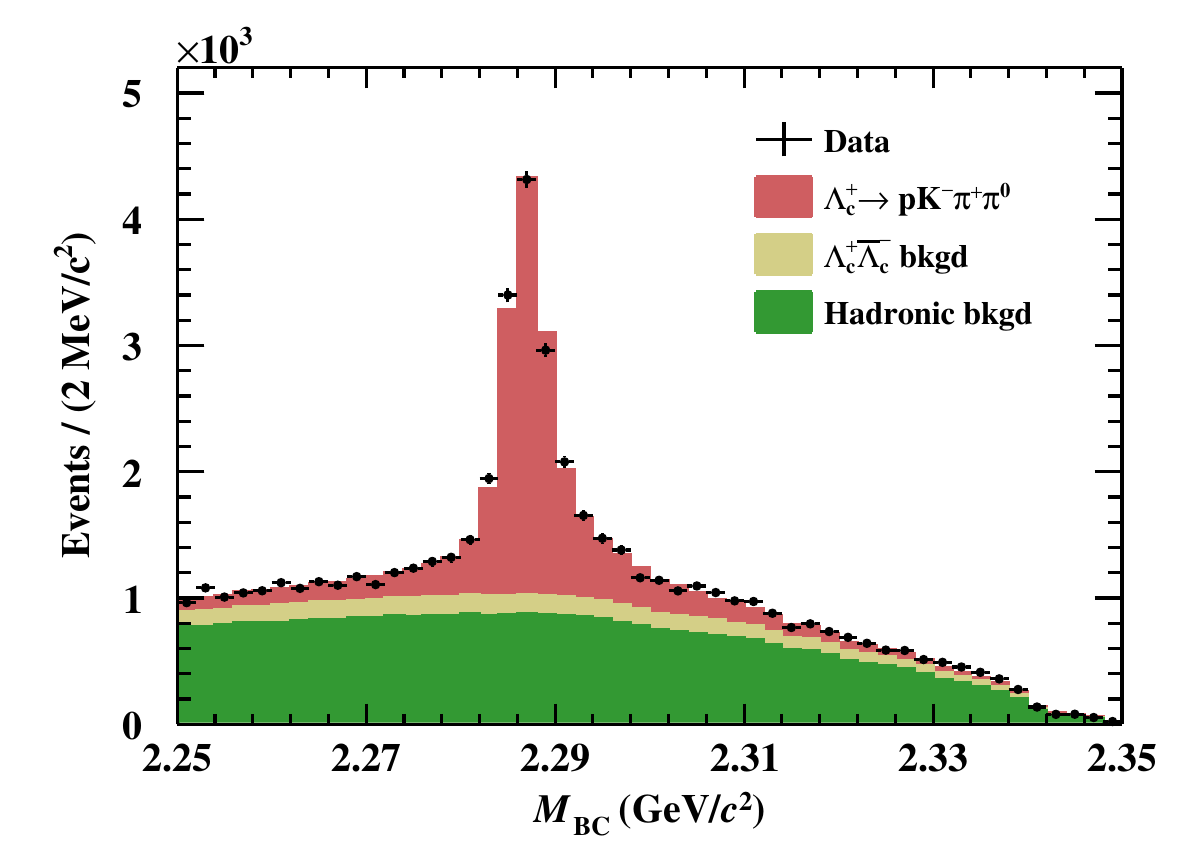}}
\caption{$M_{\rm BC}$ distributions for $\Lcppipipi$ and $\Lcpkpipi$ after ST event selection. The MC histograms are scaled according to their simulated luminosity or by comparison with the $M_{\rm BC}$ distribution in data. Black points with error bars represent data. The shaded red, yellow, and green histograms represent the signal, $\Lcpair$ background and hadronic background components, respectively.}
\label{fig:mbc_tot_beforeNN}
\end{figure}

Fig.~\ref{fig:mbc_tot_beforeNN} compares the $M_{\rm BC}$ distributions for the data and MC samples, after summing over seven energy points. The overall MC shape agrees well with data. A prominent $\Lcpkpipi$ signal is observed above backgrounds, whereas the $\Lcppipipi$ signal is less significant. Background studies of the inclusive MC samples reveal two components: $\Lcpair$ background events, which originate from $\Lc$ decays other than the signal modes, and generic hadronic background events from non-$\Lc$ processes. The dominant background contribution arises from hadronic events, though the $\Lcpair$ background components are also significant.

The signal purity, $S/(S+B)$, of $\Lcppipipi$ is $5.7\%$ in the MC sample, where $S$ and $B$ represent the number of signal events and background events, respectively, within the  $M_{\rm BC}$ range of ($2.280-2.295)~\mathrm{GeV}/c^2$. Further optimisation of the $\Lc$ selection using kinematic quantities as in conventional cut-based analyses is not able to improve the signal significance. Therefore, a transformer-based neural network is employed to improve the separation between signal and background.

\section{Deep-learning-based signal identification}\label{sec:DNN}
The large backgrounds remaining after the selection described in the previous section, especially for the Cabibbo-suppressed mode, call for a powerful tool to distinguish $\Lcpair$ signal samples from the two background components. Inspired by the notable case of jet tagging research at the LHC~\cite{DNN:larkoski2020jet, DNN:kogler2019jet}, we employ a DNN known as Particle Transformer (ParT)~\cite{DNN:qu2022particle}. ParT is a state-of-the-art jet tagging algorithm at LHC based on the Transformer architecture~\cite{DNN:vaswani2017attention}, which leverages multiple input variables to achieve improved classification performance. The ParT algorithm was first adapted to BESIII in the observation of $\Lambda_c^+\rightarrow p\pi^0$~\cite{DNN:PhysRevD.111.L051101}. In this work, a similar analysis methodology is applied. 

The dataset used in this section consists of signal MC samples for $\Lcppipipi$ and $\Lcpkpipi$, $\Lcpair$ MC samples, and hadronic MC samples after the previously-described analysis. To improve the DNN performance across both channels, a deep learning technique called data augmentation~\cite{DNN:shorten2019survey} is employed, training a single unified model using samples from both channels. All samples are shuffled randomly and re-sampled with replacement, then divided into training, validation, and testing sets in a 7:1:2 ratio. The training set is used for model optimisation, while the validation set monitors potential underfitting or overfitting and assists in hyper-parameter tuning. The testing set is used to extract the shape of each component, estimate the yields of $\Lcpair$ background components, and estimate signal efficiencies in the DNN veto step.

All charged tracks and showers recorded in the event are treated as low-level objects, and their corresponding features are fed into the neural network. The objects are represented as a point cloud~\cite{DNN:qu2020jet}, i.e., an unordered and permutation-invariant set of points. Each point corresponds to a particle and carries a multi-dimensional feature vector. For each charged track, features include the charge, the momentum, helix parameters describing the spatial trajectory of the track, and parameters characterizing the normalized deviation of ${\rm d}E/{\rm d}x$ or TOF PID measurements from their expected values under different particle hypotheses. For each shower, features include the azimuthal and polar angles in the center-of-mass frame, the EMC energy deposition, the number of crystals per shower, timing information, and parameters characterizing the spatial spread of energy deposition among nearby crystals. The consistency of these features between data and MC simulation samples has been verified~\cite{DNN:PhysRevD.111.L051101}. Additionally, correlated pairwise features defined in the ParT are calculated and hard-coded as a bias, enabling the network to use kinematic information and capture potential correlations between particles efficiently.

\begin{figure}[htbp]
\centering
\subfigure{\includegraphics[width=0.45\textwidth]{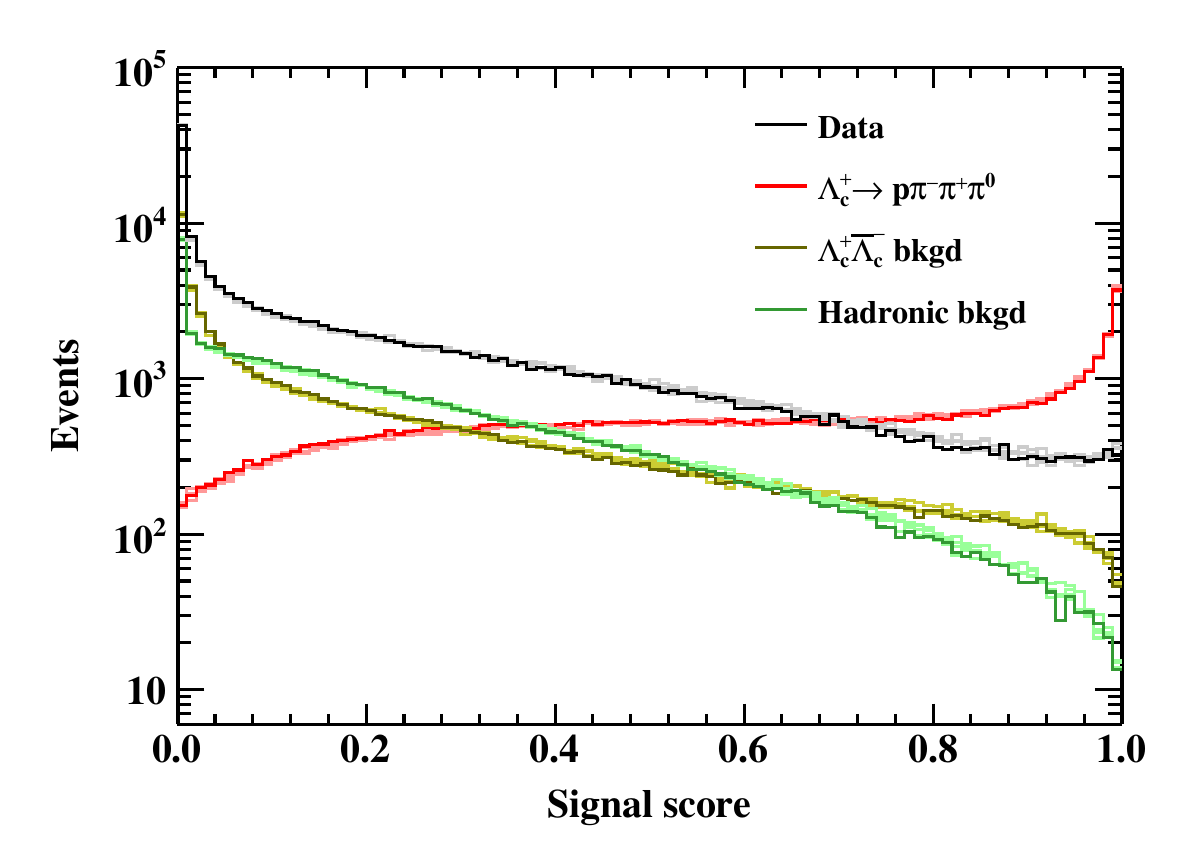}}
\subfigure{\includegraphics[width=0.45\textwidth]{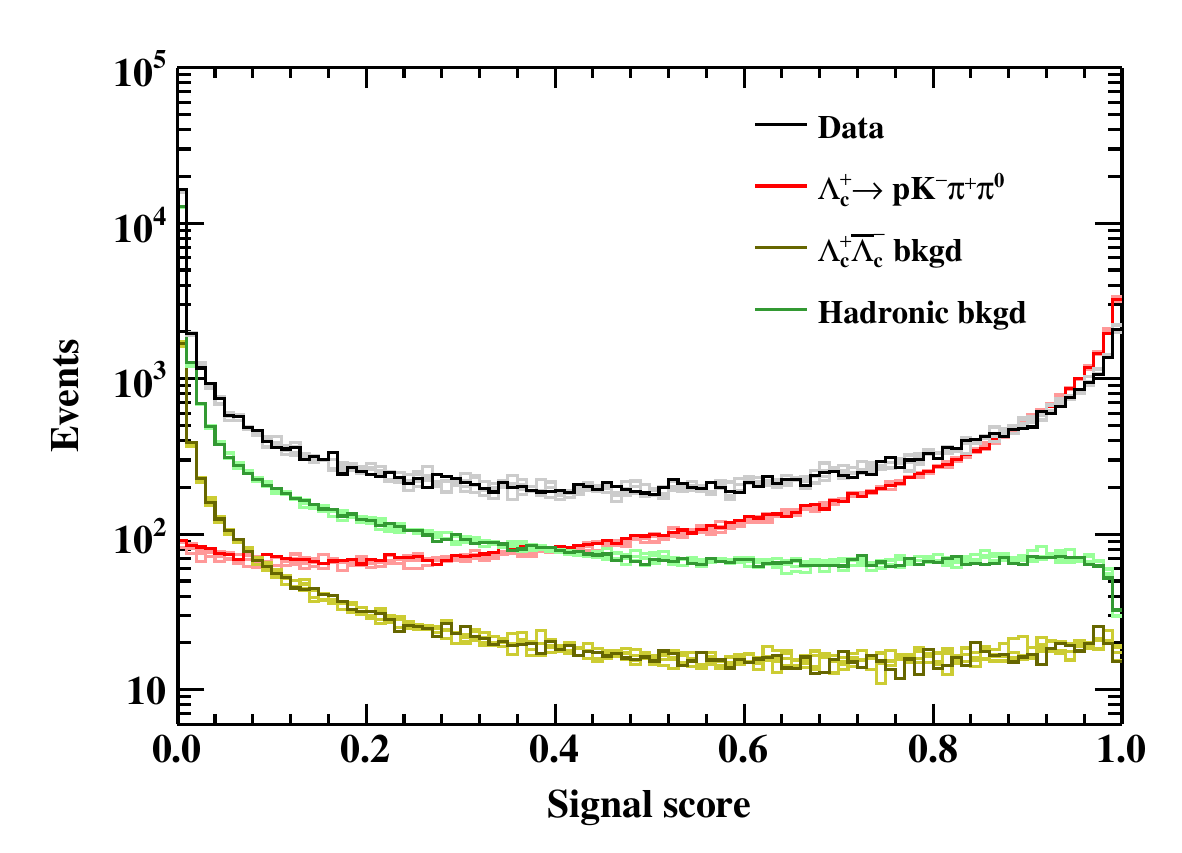}}
\caption{The distributions of signal scores of (left) $\Lcppipipi$ and (right) $\Lcpkpipi$. The light lines are original distributions from five models, while dark lines are distributions after averaging. The black line represents data. The dashed red, yellow, and green lines represent the signal, $\Lcpair$ background and hadronic background components, respectively.}
\label{fig:score}
\end{figure}

The hyperparameters controlling the network scale have been fine-tuned to balance between algorithm performance, computational cost, and potential underfitting or overfitting. The ParT model is then trained for 100 epochs with a batch size of 512. The initial learning rate is 0.001, remaining constant for the first $70$ epochs, then decreasing exponentially to $1\%$ of the initial value at the end of training. The dropout technique~\cite{DNN:srivastava2014dropout} is applied in the classification attention block. These hyperparameters have also been optimised to improve performance. A deep learning technique known as model ensembling is employed, in which five models with identical architecture and hyperparameters are trained individually. Each model outputs three classification scores for each event, representing the estimated probability that the sample belongs to three categories. Since including the $\Lcpair$ background score and the hadronic background score does not lead to significant improvement, only the signal score, as shown in Fig.~\ref{fig:score}, is further used in this analysis. Subsequently, signal scores from five models are averaged to obtain more stable and robust results. To further suppress background, a threshold of 0.75 is applied to the averaged signal score. This threshold is optimised by maximizing the figure-of-merit for the signal channel $\Lcppipipi$, defined as $\frac{S}{\sqrt{S+B}}$, where $S$ and $B$ represent the expected signal and background yields, respectively.

\section{Determination of signal yields}\label{sec:fit}
A simultaneous unbinned maximum-likelihood fit is performed to the $M_{\mathrm{BC}}$ distributions of $\Lcppipipi$ and $\Lcpkpipi$ at seven center-of-mass energy points to determine the relative BF $\frac{\mathcal{B}(\Lcppipipi)}{\mathcal{B}(\Lcpkpipi)}$. In the fit, the shapes of the signal, $\Lcpair$ background, and other hadronic background are derived from the MC samples in the testing set after applying the DNN veto. The signal shape is further convolved with a Gaussian function to account for resolution differences between data and MC simulation; Gaussian parameters are left free but are common to both channels and all energy points.

The yields of the $\Lcpair$ background components are fixed according to MC studies for both decay channels. The yields of the signal and hadronic background in $\Lcpkpipi$, as well as the hadronic background yield in $\Lcppipipi$, are left free in the fit. The signal yields in $\Lcppipipi$ are determined via Eq.~\eqref{eq:rbf} through the relative BF, which is treated as a free parameter shared among both channels and all energy points. Signal efficiencies are evaluated using MC samples from the testing set. 

\begin{figure}[htbp]
\centering
\subfigure{\includegraphics[width=0.45\textwidth]{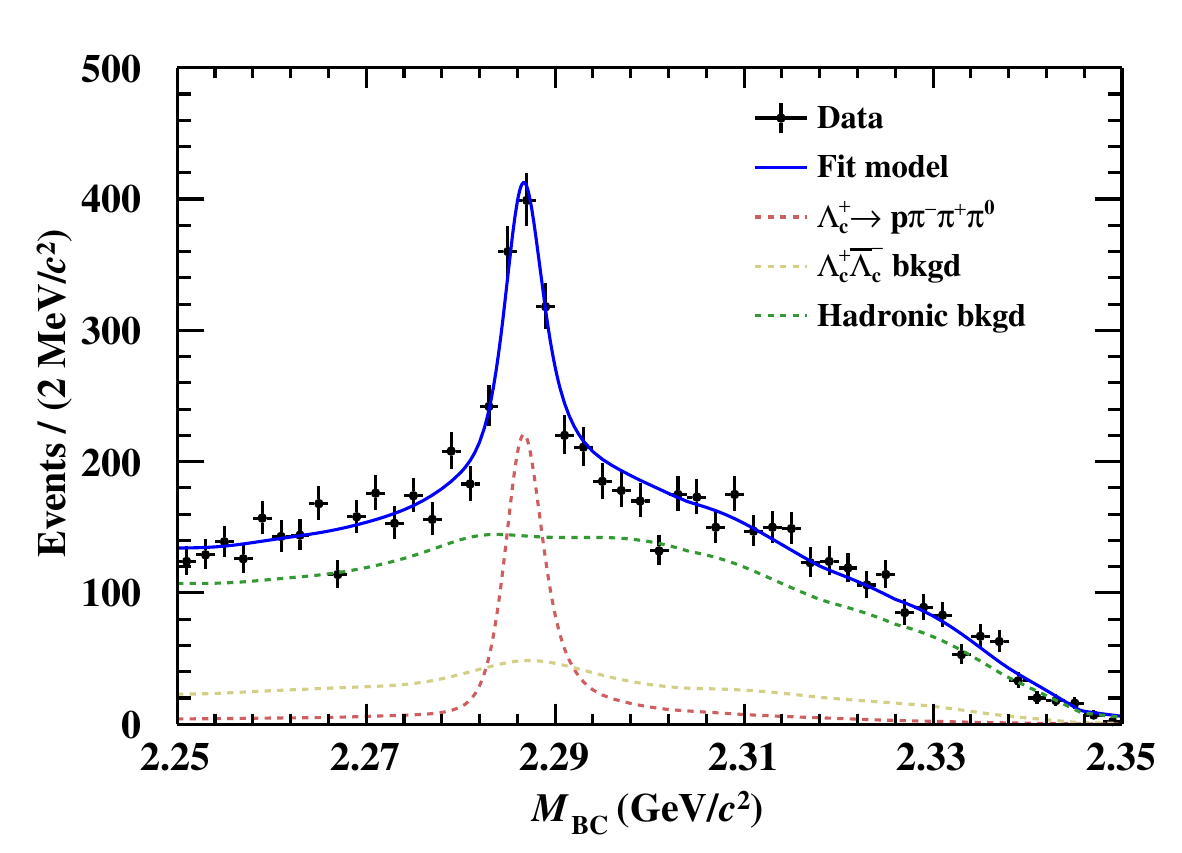}}
\subfigure{\includegraphics[width=0.45\textwidth]{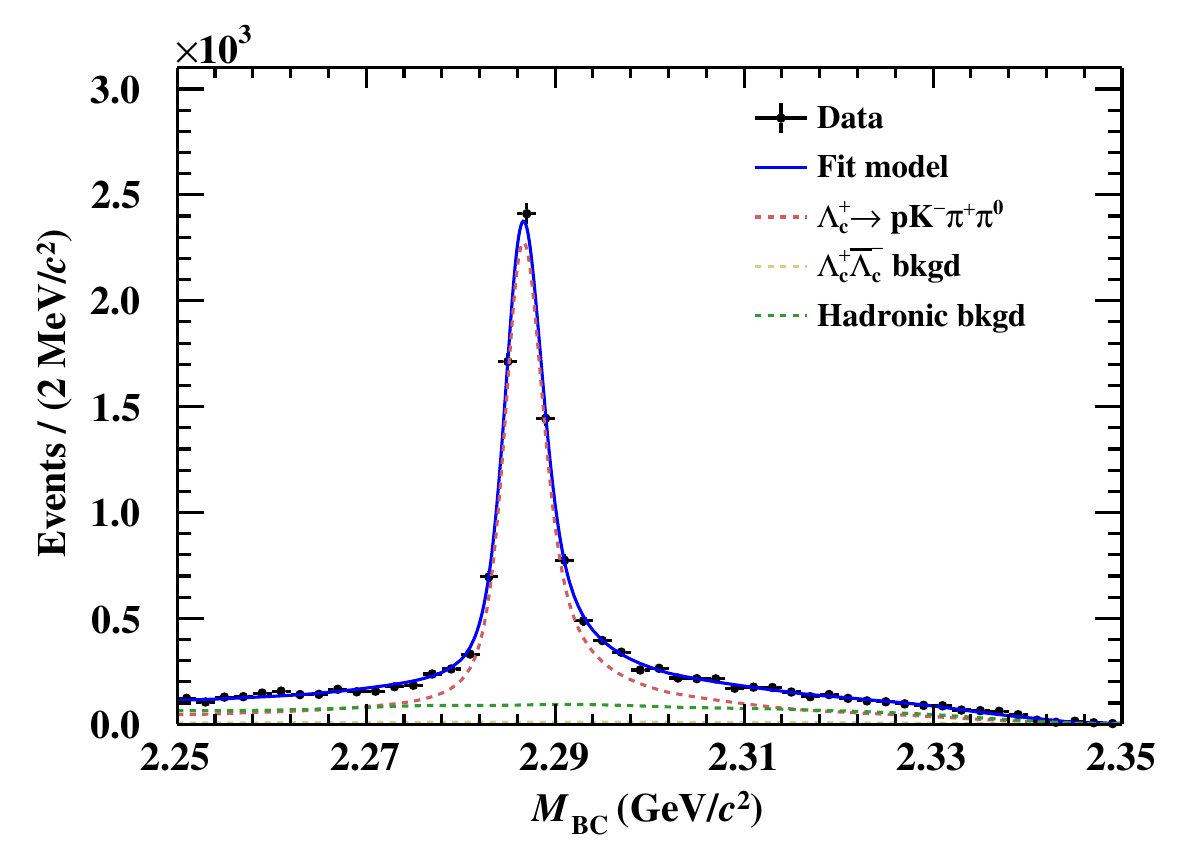}}
\caption{Fit results for (left) $\Lcppipipi$ and (right) $\Lcpkpipi$ after the DNN veto. Black points with error bars represent data. The blue line represents the fit models. The dashed red, yellow, and green lines represent the signals, $\Lc$ background and hadronic background components, respectively.}
\label{fig:fit_tot}
\end{figure}

The fitted $M_{\mathrm{BC}}$ distributions, summed over the seven energy points, are shown in Fig.~\ref{fig:fit_tot}. The measured signal yields are $894.2 \pm 62.8$ for $\Lcppipipi$ and $10\,464.0 \pm 138.9$ for $\Lcpkpipi$, resulting in a ratio of branching fractions of
\[
\frac{\mathcal{B}(\Lcppipipi)}{\mathcal{B}(\Lcpkpipi)} = 0.156 \pm 0.011.
\]
The signal efficiencies and fitted yields at each center-of-mass energy are summarised in Table~\ref{tab:effs_and_yields}. All uncertainties quoted in this section are statistical only. The signal purity of $\Lcppipipi$ increased from $5.7\%$ before applying the DNN veto to $31.9\%$ afterward from $2.280~\mathrm{GeV}/c^2$ to $2.295~\mathrm{GeV}/c^2$ region, demonstrating the significant improvement in sensitivity achieved by the neural network approach.

\begin{table}[htbp]
\small
\centering
\caption{Signal efficiencies and signal yields at each center-of-mass energy. Efficiencies include the ST and DNN vetoes. The uncertainties of $\epsilon_\mathrm{sig}$ are similar across energy points due to equal numbers of signal MC samples simulated at each energy point ($i$).}
\begin{tabular}{c|c|c|c|c}
\hline \hline
$\sqrt{s}~(\mathrm{GeV})$ &
\makecell[c]{$\epsilon_\mathrm{sig}^i$ for \\ $\Lcppipipi$~(\%)} &
\makecell[c]{$N_\mathrm{sig}^i$        for \\ $\Lcppipipi$}    &
\makecell[c]{$\epsilon_\mathrm{sig}^i$ for \\ $\Lcpkpipi$~(\%)} &
\makecell[c]{$N_\mathrm{sig}^i$        for \\ $\Lcpkpipi$}     \\
\hline
4.5995  & $9.88\pm0.07$ & $127.7\pm23.7$  & $17.54\pm0.07$ & $1437.3\pm45.6$ \\
4.6119  & $9.69\pm0.07$ & $20.8\pm9.6$   & $17.20\pm0.07$ & $236.2\pm19.0$  \\
4.6280  & $9.41\pm0.07$ & $107.9\pm21.8$  & $17.13\pm0.07$ & $1258.1\pm47.2$ \\
4.6409  & $9.47\pm0.07$ & $109.2\pm21.9$  & $17.17\pm0.07$ & $1267.3\pm48.6$ \\
4.6612  & $9.33\pm0.07$ & $111.1\pm22.1$  & $17.18\pm0.07$ & $1308.8\pm50.9$ \\
4.6819  & $9.15\pm0.07$ & $329.7\pm38.1$ & $16.95\pm0.07$ & $3907.7\pm86.8$ \\
4.6988  & $8.87\pm0.07$ & $87.9\pm19.7$   & $16.54\pm0.07$ & $1048.7\pm46.3$  \\
\hline
Total   & - & $894.2\pm62.8$ & - & $10464.0\pm138.9$\\
\hline \hline
\end{tabular}
\label{tab:effs_and_yields}
\end{table}


\section{Systematic uncertainties}\label{sec:sys}
The analysis simultaneously considers both the signal and reference channels. Owing to their similar final-state topologies and comparable event selection criteria, several sources of systematic uncertainty are significantly reduced, such as those associated with EMC shower reconstruction, pion reconstruction, and the $\Delta E$ requirement. Furthermore, the systematic uncertainty related to the total number of produced $\Lcpair$ pairs cancels in the ratio defined in Eq.~\eqref{eq:rbf}. The remaining sources of systematic uncertainty are summarised in Table~\ref{tab:syserr} and discussed below.

\begin{table}[htbp]
\centering
\caption{Relative systematic uncertainties.}
\begin{tabular}{cc}
\hline\hline
Source & Uncertainty~($\%$)\\
\hline
Tracking         & 0.3\\
Particle Identification (PID)   & 0.2\\
Signal MC model  & 0.8 \\
DNN model        & 1.9\\
DNN domain shift & 4.6\\
Signal shape     & 0.1\\
Hadronic background shape  & 6.5\\
$\Lcpair$ background shape  & 4.3\\
$\Lcpair$ background yields & 0.9\\
\hline
{Total} & 9.3\\
\hline\hline
\end{tabular}
\label{tab:syserr}
\end{table}

\begin{itemize}
    \item $\mathbf{Tracking~and~PID}$. The systematic uncertainties associated with tracking and PID for $\Lcppipipi$ and $\Lcpkpipi$ are estimated by binning the MC samples in the ($P_t$, $\cos\theta$)) space for tracking and in the ($P$, $\cos\theta$) space for PID. Results for each kinematic bin are obtained from the control samples of $J/\phi\to p\bar{p}\pi^+\pi^-$ for protons and pions, and $J/\phi\to K_S^0K^\pm\pi^\mp\to K\pi\pi\pi$ for kaons. Due to the analysis method and the similarity in momentum distributions of charged particles between the two channels, the corresponding systematic uncertainties are expected to partially cancel. The resulting total systematic uncertainty is $0.3\%$ for tracking and $0.2\%$ for PID.
    \item $\mathbf{Signal~MC~model}$. The systematic uncertainty caused by the MC model is estimated by adding several resonance states into the original phase-space-generated $\Lcppipipi$ MC samples, including $\Lc\to\Delta^0\rho^+, \Lc\to\Delta^+\rho^0$, and $\Lc\to\Delta^{++}\rho^-$ decays. These resonance states are chosen based on analysing discrepancies in two-body invariant mass distributions between data and original signal MC samples. The variation of relative BF in the fit result, after adding resonance states, $0.8\%$, is set as the systematic uncertainty.
    \item $\mathbf{DNN~classifier}$. The systematic uncertainties associated with DNN classifier are estimated following a previous BESIII study~\cite{DNN:PhysRevD.111.L051101}. Two types of uncertainties are considered: model uncertainty and domain shift. Model uncertainty arises from various sources, e.g., randomness in the training process, inherent limitations of the model itself, an insufficient model structure, the influence of unknown samples, and incomplete coverage of the training set. This uncertainty is estimated by comparing the nominal result with that from an alternative model trained with different hyperparameters controlling the DNN architecture. The difference of relative BF, $1.9\%$, is set as the systematic uncertainty. Domain shift refers to a potential discrepancy between the distributions of MC samples used for training and data used for inference. The leading MC-to-data bias is expected to be cancelled in the relative BF $\mathcal{B}(\Lcppipipi)/\mathcal{B}(\Lcpkpipi)$. This assumption has been validated using control samples of $\Lambda_c^+\rightarrow pK_S^0\pi^0$ and $\Lambda_c^+\rightarrow pK_S^0\eta$, whose relative BF remains stable under any arbitrary DNN veto, and the largest shift from the nominal result, $4.6\%$, is set as the systematic uncertainty.
    \item $\mathbf{Fit~model}$. This systematic uncertainty arises from issues with several inputs to the simultaneous fit. The uncertainties are estimated by calculating the variation of the relative BF after altering several options. For the signal shape, the mean and standard deviation of the Gaussian function used to convolve with signal shape are altered by $\pm1\sigma$, yielding an uncertainty of $0.1\%$. For the hadronic background shape, the MC simulated shape is altered to the ARGUS function~\cite{sys:ALBRECHT1990278}, causing an uncertainty of $6.5\%$. For the $\Lcpair$ background shape, the MC simulated shape is altered to the sum of the MC simulated shapes of several resonance states in the $\Lcpair$ background components and an ARGUS function, leading to an uncertainty of $4.3\%$. These resonance states are chosen by the topological analysis of the $\Lcpair$ backgrounds. For the $\Lcpair$ background yield, the fixed yield is altered by $\pm1\sigma$, which gives an uncertainty of $0.9\%$.
\end{itemize}


\section{Summary and discussion}\label{sec:sum}
Using $e^+e^-$ collision data corresponding to an integrated luminosity of $4.5~\mathrm{fb}^{-1}$ collected with the BESIII detector at center-of-mass energies between $4.5995~\mathrm{GeV}$ and $4.6988~\allowbreak\mathrm{GeV}$, we report an observation of the decay $\Lcppipipi$. The reported BF excludes the decays $\Lc\to p\omega$, $p\eta$, and $p\phi$, followed by $\omega,\eta, \phi\to\pi^+\pi^-\pi^0$. The BF of $\Lcppipipi$ relative to $\Lcpkpipi$ is determined to be
\[
\frac{\mathcal{B}(\Lcppipipi)}{\mathcal{B}(\Lcpkpipi)} = 0.156 \pm 0.011_{\mathrm{stat}} \pm 0.015_{\mathrm{syst}},
\]
which is higher than the ratio of Cabibbo-Kobayashi-Maskawa matrix elements $|V_{cd}/V_{cs}|^2=0.054\pm0.001$~\cite{intro:ParticleDataGroup:2026mpi}. Possible explanations for this deviation include complex resonance structures and potential interference between the factorizable and non-factorizable amplitudes. The result provides a new input for studies of Cabibbo-suppressed and Cabibbo-favoured decay dynamics.

Using the absolute BF of the reference channel $\mathcal{B}(\Lcpkpipi) = (4.90~\pm~0.10_{\mathrm{stat}} \pm 0.11_{\mathrm{syst}}) \times 10^{-2}$ ~\cite{sum:liuying}, the absolute BF of $\Lcppipipi$ is calculated to be
\[
\mathcal{B}(\Lcppipipi) = (7.64 \pm 0.54_{\mathrm{stat}} \pm 0.71_{\mathrm{syst}} \pm 0.23_{\mathrm{ref}}) \times 10^{-3},
\]
which shows a significant deviation from the theoretical prediction $\mathcal{B}(\Lcppipipi) = (3.04 \pm 0.76) \times 10^{-3}$.

Taking $\mathcal{B}(\Lc\to n\pi^+\pi^-\pi^+) = (4.5~\pm~0.8_{\mathrm{tot}})\times10^{-3}$~\cite{sum:Ablikim_2023,intro:ParticleDataGroup:2026mpi}, $\mathcal{B}(\Lcppipipi)/\mathcal{B}(\Lc\allowbreak\to n\pi^+\pi^-\pi^+)$ is calculated to be $1.7 \pm 0.4_{\mathrm{tot}}$. This result provides useful input for testing isospin symmetry in the charmed baryon sector. The BFs of $\Lcppipipi$ with resonance states $p\omega$, $p\phi$ and $p\eta$, which are not regarded as signal events in this analysis, are estimated to be 
\[
\begin{aligned}
    \mathcal{B}(\Lc\to p\omega)\times\mathcal{B}(\omega\to \pi^+\pi^-\pi^0)&=(8.0\pm0.9_{\mathrm{tot}})\times10^{-4},\\
    \mathcal{B}(\Lc\to p\phi)\times\mathcal{B}(\phi\to \rho\pi+\pi^+\pi^-\pi^0)&=(1.56\pm0.20_{\mathrm{tot}})\times10^{-4},\\
    \mathcal{B}(\Lc\to p\eta)\times\mathcal{B}(\eta\to \pi^+\pi^-\pi^0)&=(3.43\pm0.19_{\mathrm{tot}})\times10^{-4},
\end{aligned}
\]
via the PDG~\cite{intro:ParticleDataGroup:2026mpi}. The sum of these BFs is $(1.3\pm0.1_{\mathrm{tot}})\times10^{-3}$. These contributions are too small to account for the discrepancy between the measured BF and the theoretical prediction. Results in this section provide several inputs for phenomenological studies on the underlying dynamics of charmed baryon decays.

In this analysis, a general deep learning framework based on a transformer architecture has demonstrated excellent capability in distinguishing signal events from $\Lcpair$ background components and hadronic backgrounds, increasing the signal purity from $5.7\%$ to $31.9\%$. This work establishes the first observation of $\Lcppipipi$ and highlights the potential of advanced deep learning techniques in improving the precision of charmed baryon measurements.


\acknowledgments
The BESIII Collaboration thanks the staff of BEPCII (https://cstr.cn/31109.02.BEPC) and the IHEP computing center for their strong support. This work is supported in part by National Key R\&D Program of China under Contracts Nos. 2023YFA1606000, 2023YFA1606704, 2025YFA1613900; National Natural Science Foundation of China (NSFC) under Contracts Nos. 11635010, 11935015, 11935016, 11935018, 12025502, 12035009, 12035013, 12061131003, 12192260, 12192261, 12192262, 12192263, 12192264, 12192265, 12221005, 12225509, 12235017, 12342502, 12361141819, 12535005; the Chinese Academy of Sciences (CAS) Large-Scale Scientific Facility Program; CAS Project for Young Scientists in Basic Research No. YSBR-117; the Strategic Priority Research Program of Chinese Academy of Sciences under Contract No. XDA0480600; CAS under Contract No. YSBR-101; 100 Talents Program of CAS; The Institute of Nuclear and Particle Physics (INPAC) and Shanghai Key Laboratory for Particle Physics and Cosmology; ERC under Contract No. 758462; German Research Foundation DFG under Contract No. FOR5327; Istituto Nazionale di Fisica Nucleare, Italy; Knut and Alice Wallenberg Foundation under Contracts Nos. 2021.0174, 2021.0299, 2023.0315; Ministry of Development of Turkey under Contract No. DPT2006K-120470; National Research Foundation of Korea under Contract No. NRF-2022R1A2C1092335; National Science and Technology fund of Mongolia; Polish National Science Centre under Contract No. 2024/53/B/ST2/00975; STFC (United Kingdom); Swedish Research Council under Contract No. 2019.04595; U. S. Department of Energy under Contract No. DE-FG02-05ER41374


\clearpage
\bibliographystyle{JHEP}
\bibliography{biblio.bib}


\clearpage
\include{authorlist_2026-02-10}
\end{document}

%% file: authorlist_2026-02-10.tex
M.~Ablikim$^{1}$\BESIIIorcid{0000-0002-3935-619X},
M.~N.~Achasov$^{4,c}$\BESIIIorcid{0000-0002-9400-8622},
P.~Adlarson$^{83}$\BESIIIorcid{0000-0001-6280-3851},
X.~C.~Ai$^{89}$\BESIIIorcid{0000-0003-3856-2415},
C.~S.~Akondi$^{31A,31B}$\BESIIIorcid{0000-0001-6303-5217},
R.~Aliberti$^{39}$\BESIIIorcid{0000-0003-3500-4012},
A.~Amoroso$^{82A,82C}$\BESIIIorcid{0000-0002-3095-8610},
Q.~An$^{78,65,\dagger}$,
Y.~H.~An$^{89}$\BESIIIorcid{0009-0008-3419-0849},
M.~S.~Anderson$^{39}$\BESIIIorcid{0009-0008-1550-2632}
% ...
\\
\vspace{0.2cm}
(BESIII Collaboration)\\
\vspace{0.2cm} {\it
$^{1}$ Institute of High Energy Physics, Beijing 100049, People's Republic of China\\
% ...
$^{4}$ Budker Institute of Nuclear Physics SB RAS (BINP), Novosibirsk 630090, Russia\\
% ...
$^{31}$ INFN Sezione di Ferrara, (A)INFN Sezione di Ferrara, I-44122, Ferrara, Italy; (B)University of Ferrara, I-44122, Ferrara, Italy\\
% ...
$^{39}$ Johannes Gutenberg University of Mainz, Johann-Joachim-Becher-Weg 45, D-55099 Mainz, Germany\\
% ...
$^{65}$ State Key Laboratory of Particle Detection and Electronics, Beijing 100049, Hefei 230026, People's Republic of China\\
% ...
$^{78}$ University of Science and Technology of China, Hefei 230026, People's Republic of China\\
% ...
$^{82}$ University of Turin and INFN, (A)University of Turin, I-10125, Turin, Italy; (B)University of Eastern Piedmont, I-15121, Alessandria, Italy; (C)INFN, I-10125, Turin, Italy\\
$^{83}$ Uppsala University, Box 516, SE-75120 Uppsala, Sweden\\
% ...
$^{89}$ Zhengzhou University, Zhengzhou 450001, People's Republic of China\\

\vspace{0.2cm}
$^{\dagger}$ Deceased\\
% ...
$^{c}$ Also at the Novosibirsk State University, Novosibirsk, 630090, Russia\\
% ...

}

%% file: biblio.bib
@article{intro:cheng2022charmed,
  title={Charmed baryon physics circa 2021},
  author={Cheng, Hai Yang},
  journal={Chin. J. Phys.},
  volume={78},
  pages={324--362},
  year={2022},
  publisher={Elsevier},
  doi={10.1016/j.cjph.2022.06.021} 
}

@article{intro:chau1983quark,
  title={Quark mixing in weak interactions},
  author={Chau, Ling Lie},
  journal={Phys. Rept.},
  volume={95},
  number={1},
  pages={1--94},
  year={1983},
  publisher={Elsevier},
  doi={10.1016/0370-1573(83)90043-1}
}

@article{intro:chau1986quark,
  title={Quark-diagram analysis of two-body charm decays},
  author={Chau, Ling Lie and Cheng, Hai Yang},
  journal={Phys. Rev. Lett.},
  volume={56},
  number={16},
  pages={1655},
  year={1986},
  publisher={APS},
  doi={10.1103/PhysRevLett.56.1655}
}

@article{intro:chau1996analysis,
  title={Analysis of two-body decays of charmed baryons using the quark-diagram scheme},
  author={Chau, Ling Lie and Cheng, Hai Yang and Tseng, B},
  journal={Phys. Rev. D},
  volume={54},
  number={3},
  pages={2132},
  year={1996},
  publisher={APS},
  doi={10.1103/PhysRevD.54.2132}
}

@article{intro:li2026experimental,
   title={Experimental overview on the charmed baryon decays},
   volume={50},
   ISSN={2058-6132},
   url={http://dx.doi.org/10.1088/1674-1137/ae1187},
   DOI={10.1088/1674-1137/ae1187},
   number={2},
   journal={Chin. Phys. C},
   publisher={IOP Publishing},
   author={Li, Pei Rong and Lyu, Xiao Rui and Zheng, Yang Heng},
   year={2026},
   month=feb,
   pages={022002}
}

@article{intro:gronau2018overview,
  title={Overview of ${\Lambda}_c$ decays},
  author={Gronau, Michael and Rosner, Jonathan L},
  journal={Phys. Rev. D},
  volume={97},
  number={11},
  pages={116015},
  year={2018},
  publisher={APS},
  doi={10.1103/PhysRevD.97.116015}
}

@article{intro:gronau2018addendum,
  title = {Addendum to “Overview of ${\Lambda}_c$ decays”},
  author = {Gronau, Michael and Rosner, Jonathan L. and Wohl, Charles G.},
  journal = {Phys. Rev. D},
  volume = {98},
  issue = {7},
  pages = {073003},
  numpages = {3},
  year = {2018},
  month = {Oct},
  publisher = {American Physical Society},
  doi = {10.1103/PhysRevD.98.073003},
  url = {https://link.aps.org/doi/10.1103/PhysRevD.98.073003}
}

@article{intro:geng20183,
  title={{SU}(3) symmetry breaking in charmed baryon decays},
  author={Geng, CQ and Hsiao, YK and Liu, Chia Wei and Tsai, Tien Hsueh},
  journal={Eur. Phys. J. C},
  volume={78},
  number={7},
  pages={593},
  year={2018},
  publisher={Springer},
  doi={10.1140/epjc/s10052-018-6075-7}
}

@article{intro:ParticleDataGroup:2026mpi,
    author = {Takahashi, F. and others},
    collaboration = {Particle Data Group},
    title = {Review of Particle Physics},
    doi = {10.1142/s0217751x26300115},
    journal = {Int. J. Mod. Phys. A},
    volume = {41},
    number = {22},
    pages = {2630011},
    year = {2026}
}

@article{intro:ablikim2022measurement,
  title={Measurement of the branching fraction of the singly Cabibbo-suppressed decay ${\Lambda}_c^+\to{\Lambda} {K}^+$},
  author={Ablikim, M and others},
  collaboration = {BESIII},
  journal={Phys. Rev. D},
  volume={106},
  number={11},
  pages={L111101},
  year={2022},
  publisher={APS},
  doi={10.1103/PhysRevD.106.L111101}
}

@article{intro:Ablikim_2022_1,
doi = {10.1088/1674-1137/ac80b4},
url = {https://doi.org/10.1088/1674-1137/ac80b4},
year = {2022},
month = {nov},
publisher = {Chinese Physical Society and the Institute of High Energy Physics of the Chinese Academy of Sciences and the Institute of Modern Physics of the Chinese Academy of Sciences and IOP Publishing Ltd},
volume = {46},
number = {11},
pages = {113002},
author = {M. Ablikim and others},
collaboration = {BESIII},
title = {Measurement of integrated luminosities at {BESIII} for data samples at center-of-mass energies between 4.0 and 4.6 {GeV}},
journal = {Chin. Phys. C},
}

@article{intro:Ablikim_2022_2,
doi = {10.1088/1674-1137/ac84cc},
url = {https://doi.org/10.1088/1674-1137/ac84cc},
year = {2022},
month = {nov},
publisher = {Chinese Physical Society and the Institute of High Energy Physics of the Chinese Academy of Sciences and the Institute of Modern Physics of the Chinese Academy of Sciences and IOP Publishing Ltd},
volume = {46},
number = {11},
pages = {113003},
author = {M. Ablikim and others},
collaboration = {BESIII},
title = {Luminosities and energies of $e^+e^-$ collision data taken between $\sqrt{s}=$4.61 {GeV} and 4.95 {GeV} at {BESIII}},
journal = {Chin. Phys. C},
}

@article{intro:Li2021iwf,
    author = {Li, Hai Bo and Lyu, Xiao Rui},
    title = {Study of the standard model with weak decays of charmed hadrons at {BESIII}},
    journal = {Natl. Sci. Rev.},
    volume = {8},
    number = {11},
    pages = {nwab181},
    year = {2021},
    month = {10},
    issn = {2095-5138},
    doi = {10.1093/nsr/nwab181},
    url = {https://doi.org/10.1093/nsr/nwab181}
}

@article{det:ABLIKIM2010345,
  title = {Design and Construction of the {BESIII} Detector},
  journal = {Nucl. Instrum. Meth. A},
  volume = {614},
  number = {3},
  pages = {345-399},
  year = {2010},
  issn = {0168-9002},
  doi = {10.1016/j.nima.2009.12.050},
  url = {https://www.sciencedirect.com/science/article/pii/S0168900209023870},
  author = {M. Ablikim and others},
  collaboration = {BESIII},
}

@article{Yu:2026zix,
    author = {Yu, Chenghui and Zhang, Yuan and Meng, Cai and Xing, Jun and Qian, Lei and Wang, Jianli and Cheng, Jian},
    title = {Sixteen-year luminosity optimization of {BEPCII} and its upgrade project},
    doi = {10.1007/s41605-026-00666-5},
    journal = {Radiat. Detect. Technol. Methods},
    volume = {10},
    number = {4},
    pages = {575--585},
    year = {2026}
}

@article{det:Ablikim_2020,
  doi = {10.1088/1674-1137/44/4/040001},
  url = {https://dx.doi.org/10.1088/1674-1137/44/4/040001},
  year = {2020},
  month = {apr},
  publisher = {Chinese Physical Society and the Institute of High Energy Physics of the Chinese Academy of Sciences and the Institute of Modern Physics of the Chinese Academy of Sciences and IOP Publishing Ltd},
  volume = {44},
  number = {4},
  pages = {040001},
  author = {M. Ablikim and others},
  collaboration = {BESIII},
  title = {Future Physics Programme of {BESIII}},
  journal = {Chin. Phys. C},
}

@article{det:li2017study,
  title={Study of {MRPC} technology for {BESIII} endcap-{TOF} upgrade},
  author={Li, Xin and Sun, Yong Jie and Li, Cheng and Liu, Zhen and Heng, Yue Kun and Shao, Ming and Wang, Xiao Zhuang and Wu, Zhi and Cao, Ping and Chen, Ming Ming and others},
  journal={Rad. Det. Tech. Meth.},
  volume={1},
  number={2},
  pages={13},
  year={2017},
  publisher={Springer},
  doi={10.1007/s41605-017-0014-2}
}

@article{det:guo2017study,
  title={The study of time calibration for upgraded end cap {TOF} of {BESIII}},
  author={Guo, Ying Xiao and Sun, Sheng Sen and An, Fen Fen and Yang, Rong Xing and Zhou, Ming and Wu, Zhi and Dai, Hong Liang and Heng, Yue Kun and Li, Cheng and Deng, Zi Yan and others},
  journal={Rad. Det. Tech. Meth.},
  volume={1},
  number={2},
  pages={15},
  year={2017},
  publisher={Springer},
  doi={10.1007/s41605-017-0012-4}
}

@article{det:cao2020design,
  title={Design and construction of the new {BESIII} endcap Time-of-Flight system with MRPC Technology},
  author={Cao, P and Chen, HF and Chen, MM and Dai, HL and Heng, YK and Ji, XL and Jiang, XS and Li, C and Li, X and Liu, SB and others},
  journal={Nucl. Instrum. Meth. A},
  volume={953},
  pages={163053},
  year={2020},
  publisher={Elsevier},
  doi={10.1016/j.nima.2019.163053}
}

@article{det:collaboration2003geant4,
  title={{GEANT4}--a simulation toolkit},
  author={Collaboration, GEANT and Agostinelli, S and others},
  collaboration = {GEANT4},
  journal={Nucl. Instrum. Meth. A},
  volume={506},
  number={3},
  pages={250-303},
  year={2003},
  doi={10.1016/S0168-9002(03)01368-8}
}

@article{det:zheng2008method,
  title={A method for detector description exchange among {ROOT} {GEANT4} and {GEANT3}},
  author={You, Zheng Yun and Liang, Yu Tie and Mao, Ya Jun},
  journal={Chin. Phys. C},
  volume={32},
  number={7},
  pages={572},
  year={2008},
  publisher={IOP Publishing},
  doi={10.1088/1674-1137/32/7/012}
}

@article{det:liang2009uniform,
  title={A uniform geometry description for simulation, reconstruction and visualization in the {BESIII} experiment},
  author={Liang, Yu Tie and Zhu, Bo and You, Zheng Yun and Liu, Kun and Ye, Hong Xue and Xu, Guang Ming and Wang, Si Guang and Li, Wei Dong and Liu, Huai Min and Mao, Ze Pu and others},
  journal={Nucl. Instrum. Meth. A},
  volume={603},
  number={3},
  pages={325--327},
  year={2009},
  publisher={Elsevier},
  doi={10.1016/j.nima.2009.02.036}
}

@article{det:jadach2001coherent,
  title={Coherent exclusive exponentiation for precision Monte Carlo calculations},
  author={Jadach, Stanislaw and Ward, BFL and Was, Zbigniew},
  journal={Phys. Rev. D},
  volume={63},
  number={11},
  pages={113009},
  year={2001},
  publisher={APS},
  doi={10.1103/PhysRevD.63.113009}
}

@article{det:jadach2000precision,
  title={The precision Monte Carlo event generator {KK} for two-fermion final states in $e^+e^-$ collisions},
  author={Jadach, Stanis{\l}aw and Ward, BFL and Was, Zbignev},
  journal={Comput. Phys. Commun.},
  volume={130},
  number={3},
  pages={260--325},
  year={2000},
  publisher={Elsevier},
  doi={10.1016/S0010-4655(00)00048-5}
}

@article{det:lange2001evtgen,
  title={The EvtGen particle decay simulation package},
  author={Lange, David J},
  journal={Nucl. Instrum. Meth. A},
  volume={462},
  number={1-2},
  pages={152--155},
  year={2001},
  publisher={Elsevier},
  doi={10.1016/S0168-9002(01)00089-4}
}

@article{det:rong2008event,
  title={Event generators at {BESIII}},
  author={Ping, Rong Gang},
  journal={Chin. Phys. C},
  volume={32},
  number={8},
  pages={599},
  year={2008},
  publisher={IOP Publishing},
  doi={10.1088/1674-1137/32/8/001}
}

@article{det:chen2000event,
  title={Event generator for ${J}/\psi$ and $\psi(2{S})$ decay},
  author={Chen, J C and Huang, G S and Qi, X R and Zhang, D H and Zhu, Y S},
  journal={Phys. Rev. D},
  volume={62},
  number={3},
  pages={034003},
  year={2000},
  publisher={APS},
  doi={10.1103/PhysRevD.62.034003}
}

@article{det:yang2014tuning,
  title={Tuning and Validation of the Lundcharm Model with ${J}/\psi$ Decays},
  author={Yang, Rui Ling and Ping, Rong Gang and Chen, Hong},
  journal={Chin. Phys. Lett.},
  volume={31},
  number={6},
  pages={061301},
  year={2014},
  publisher={IOP Publishing},
  doi={10.1088/0256-307X/31/6/061301}
}

@article{det:barberio1991photos,
  title={PHOTOS—a universal Monte Carlo for QED radiative corrections in decays},
  author={Barberio, Elisabetta and van Eijk, Bob and Was, Zbigniew},
  journal={Comput. Phys. Commun.},
  volume={66},
  number={1},
  pages={115--128},
  year={1991},
  publisher={Elsevier},
  doi={10.1016/0010-4655(91)90012-A}
}

@article{ST:guan2014study,
  title={Study of the efficiency of event start time determination at {BESIII}},
  author={Guan, Ying Hui and Lyu, Xiao Rui and Zheng, Yang Heng and Wang, Yi Fang},
  journal={Chin. Phys. C},
  volume={38},
  number={1},
  pages={016201},
  year={2014},
  publisher={IOP Publishing},
  doi={10.1088/1674-1137/38/1/016201}
}

@article{DNN:larkoski2020jet,
  title={Jet substructure at the Large Hadron Collider: a review of recent advances in theory and machine learning},
  author={Larkoski, Andrew J and Moult, Ian and Nachman, Benjamin},
  journal={Phys. Rept.},
  volume={841},
  pages={1--63},
  year={2020},
  publisher={Elsevier},
  doi={10.1016/j.physrep.2019.11.001}
}

@article{DNN:kogler2019jet,
  title={Jet substructure at the large hadron collider},
  author={Kogler, Roman and Nachman, Benjamin and Schmidt, Alexander and Asquith, Lily and Winkels, Emma and Campanelli, Mario and Delitzsch, Chris and Harris, Philip and Hinzmann, Andreas and Kar, Deepak and others},
  journal={Rev. Mod. Phys.},
  volume={91},
  number={4},
  pages={045003},
  year={2019},
  publisher={APS},
  doi={10.1103/RevModPhys.91.045003}
}

@InProceedings{DNN:qu2022particle,
  title = 	 {Particle Transformer for Jet Tagging},
  author =       {Qu, Hui 0Lin and Li, Cong Qiao and Qian, Si Tian},
  booktitle = 	 {Proceedings of the 39th International Conference on Machine Learning},
  pages = 	 {18281--18292},
  year = 	 {2022},
  volume = 	 {162},
  series = 	 {Proceedings of Machine Learning Research},
}

@article{DNN:vaswani2017attention,
  title={Attention is all you need},
  author={Vaswani, Ashish and Shazeer, Noam and Parmar, Niki and Uszkoreit, Jakob and Jones, Llion and Gomez, Aidan N and Kaiser, {\L}ukasz and Polosukhin, Illia},
  journal={Adv. Neural Inf. Process. Syst.},
  volume={30},
  year={2017},
  doi={https://papers.nips.cc/paper_files/paper/2017/hash/3f5ee243547dee91fbd053c1c4a845aa-Abstract.html}
}

@article{DNN:PhysRevD.111.L051101,
  title = {Observation of the singly Cabibbo-suppressed decay ${\Lambda}_c^+\to p\pi^0$},
  author = {M. Ablikim and others},
  collaboration = {BESIII},
  journal = {Phys. Rev. D},
  volume = {111},
  issue = {5},
  pages = {L051101},
  numpages = {10},
  year = {2025},
  month = {Mar},
  publisher = {American Physical Society},
  doi = {10.1103/PhysRevD.111.L051101},
  url = {https://link.aps.org/doi/10.1103/PhysRevD.111.L051101}
}

@article{DNN:shorten2019survey,
  title={A survey on image data augmentation for deep learning},
  author={Shorten, Connor and Khoshgoftaar, Taghi M},
  journal={J. Big Data},
  volume={6},
  number={1},
  pages={60},
  year={2019},
  publisher={Springer},
  doi={10.1186/s40537-019-0197-0}
}

@article{DNN:qu2020jet,
  title={Jet tagging via particle clouds},
  author={Qu, Hui Lin and Gouskos, Loukas},
  journal={Phys. Rev. D},
  volume={101},
  number={5},
  pages={056019},
  year={2020},
  publisher={APS},
  doi={10.1103/PhysRevD.101.056019}
}

@article{DNN:srivastava2014dropout,
  title={Dropout: a simple way to prevent neural networks from overfitting},
  author={Srivastava, Nitish and Hinton, Geoffrey and Krizhevsky, Alex and Sutskever, Ilya and Salakhutdinov, Ruslan},
  journal={J. Mach. Learn. Res.},
  volume={15},
  number={1},
  pages={1929--1958},
  year={2014},
  publisher={JMLR. org},
  doi={https://dl.acm.org/doi/abs/10.5555/2627435.2670313}
}

@article{sys:ALBRECHT1990278,
    title = {Search for hadronic $b\rightarrow u$ decays},
    journal = {Phys. Lett. B},
    collaboration = {ARGUS},
    volume = {241},
    number = {2},
    pages = {278-282},
    year = {1990},
    issn = {0370-2693},
    doi = {https://doi.org/10.1016/0370-2693(90)91293-K},
    url = {https://www.sciencedirect.com/science/article/pii/037026939091293K},
    author = {H. Albrecht and others}
}

@article{sum:liuying,
  title={Measurements of the absolute branching fractions of the ${\Lambda}_{c}^{+}$ hadronic decays},
  author={M. Ablikim and others},
  collaboration = {BESIII},
  journal={JHEP},
  volume={2026},
  number={6},
  pages={269},
  year={2026},
  publisher={Springer},
  doi = {10.1007/JHEP06(2026)269},
}

@article{sum:Ablikim_2023,
title = {Observations of the {C}abibbo-Suppressed decays ${\Lambda}_c^+\to n\pi^+\pi^0$, $n\pi^+\pi^-\pi^+$ and the {C}abibbo-Favored decay ${\Lambda}_c^+\to n{K}^-\pi^+\pi^+$},
author = {M. Ablikim and others},
collaboration = {BESIII},
journal = {Chin. Phys. C},
volume = {47},
number = {2},
pages = {023001},
year = {2023},
month = {feb},
publisher = {Chinese Physical Society and the Institute of High Energy Physics of the Chinese Academy of Sciences and the Institute of Modern Physics of the Chinese Academy of Sciences and IOP Publishing Ltd},
doi = {10.1088/1674-1137/ac9d29},
url = {https://doi.org/10.1088/1674-1137/ac9d29},
}
